\documentclass[a4paper,journal]{IEEEtran}
\IEEEoverridecommandlockouts
\usepackage{cite}
\usepackage{amsmath,amssymb,amsfonts}
\usepackage{algorithmic}
\usepackage{graphicx}
\usepackage{textcomp}
\usepackage{xcolor}
\usepackage{hyperref}
\AtBeginDocument{%
  \ifdefined\extrasenglish
    \addto\extrasenglish{%
    }%
  \fi
}
\usepackage[nolist]{acronym}
\usepackage{tikz}
\usepackage{todonotes}
\usepackage{booktabs}
\usepackage{comment}
\usepackage{pgfplots}
\usepackage{pgfplotstable}
\usepackage{tabularx}
\pgfplotsset{compat=1.18}
\definecolor[named]{ACMBlue}{cmyk}{1,0.1,0,0.1}
\definecolor[named]{ACMYellow}{cmyk}{0,0.16,1,0}
\definecolor[named]{ACMOrange}{cmyk}{0,0.42,1,0.01}
\definecolor[named]{ACMRed}{cmyk}{0,0.90,0.86,0}
\definecolor[named]{ACMLightBlue}{cmyk}{0.49,0.01,0,0}
\definecolor[named]{ACMGreen}{cmyk}{0.20,0,1,0.19}
\definecolor[named]{ACMPurple}{cmyk}{0.55,1,0,0.15}
\definecolor[named]{ACMDarkBlue}{cmyk}{1,0.58,0,0.21}
\hypersetup{
    colorlinks=true,
    citecolor=ACMPurple,    % Darker link color for citations
    linkcolor=ACMBlue,      % Dark link color for internal links
    urlcolor=ACMDarkBlue    % Very dark blue for URLs
}

\newenvironment{review}
  {\color{black}}
  {}

\definecolor{drawio-blue}{HTML}{0066CC}
\definecolor{drawio-green}{HTML}{009900}
\definecolor{drawio-purple}{HTML}{6600CC}
\definecolor{drawio-gray}{HTML}{666666}
\definecolor{drawio-gold}{HTML}{CC6600}
\definecolor{drawio-red}{HTML}{CC0000
}
\newcommand{\coloredcircle}[3]{%
    \tikz[baseline=(char.base)]{
        \node[shape=circle,inner sep=1pt,fill=#2,text=#3] (char) {#1};
    }
}

\def\BibTeX{{\rm B\kern-.05em{\sc i\kern-.025em b}\kern-.08em
    T\kern-.1667em\lower.7ex\hbox{E}\kern-.125emX}}
\begin{document}

%----- Improved todo comments
\setlength{\marginparwidth}{0.6in} 

% Usage: \cristoffer{Message} or \cristoffer[options]{Message}
\newcommand{\cristoffer}[2][]{\todo[linecolor=blue,backgroundcolor=blue!25,bordercolor=blue,size=\scriptsize,#1]{#2}}

% Usage: \cristofferin{Message} or \cristofferin[options]{Message}
\newcommand{\cristofferin}[2][]{\todo[linecolor=green,backgroundcolor=green!25,bordercolor=green,inline,#1]{#2}}

% Usage: \cristoffer{Message} or \cristoffer[options]{Message}
\newcommand{\filippo}[2][]{\todo[linecolor=yellow,backgroundcolor=yellow!25,bordercolor=yellow,size=\scriptsize,#1]{#2}}

% Usage: \cristofferin{Message} or \cristofferin[options]{Message}
\newcommand{\filippoin}[2][]{\todo[linecolor=orange,backgroundcolor=orange!25,bordercolor=orange,inline,#1]{#2}}

% 3. Fixed \red command
\newcommand{\red}[1]{\textcolor{red}{#1}}

\begin{acronym}[eng]
    % A - M
    \acro{ACIR}{Abstract Circuit Intermediate Representation}
    \acro{AI}{Artificial Intelligence}
    \acro{COMPAS}{Correctional Offender Management Profiling for Alternative Sanctions}
    \acro{MLaaS}{Machine Learning-as-a-Service}
    \acro{IVC}{Incrementally Verifiable Computation}
    
    % N - Z
    \acro{ZKML}{Zero-Knowledge Machine Learning}
    \acro{ZKP}{Zero-Knowledge Proof}
    \acro{zk-SNARK}{Zero-Knowledge Succinct Non-Interactive Arguments of Knowledge}
    \acro{zkVM}{Zero-Knowledge Virtual Machine}
\end{acronym}

\title{Verifiable Data Readiness: A Zero-Knowledge Approach to Privacy-Preserving Dataset Auditing}

\author{Filippo~Scaramuzza,
        Roya~Nasiri,
        Cristoffer~Leite,
        and~Damian~A.~Tamburri% <-this % stops a space
\thanks{F.~Scaramuzza, R.~Nasiri, and C.~Leite are with Tilburg University, Eindhoven University of Technology, and Jheronimus Academy of Data Science.}% <-this % stops a space
\thanks{D.~A.~Tamburri is with the University of Sannio, Jheronimus Academy of Data Science, and NXP Semiconductors.}% <-this % stops a space
\thanks{Corresponding author: F.~Scaramuzza (e-mail: \href{mailto:f.scaramuzza@tue.nl}{f.scaramuzza@tue.nl}).}}

\maketitle

\begin{abstract}
Auditing the quality of datasets used to train \ac{AI} systems is essential to ensure fairness, reliability, and regulatory compliance. Conversely, existing data readiness frameworks universally assume unrestricted access to raw data, creating a fundamental tension with privacy regulations and intellectual property constraints that prevent data providers from exposing sensitive records to external auditors.

We present ZKData, a system that resolves this tension by enabling third-party verification of dataset quality properties without ever revealing the underlying data. ZKData leverages Zero-Knowledge Proofs (ZKPs), a cryptographic technique that allows one party to prove the truth of a statement to another without revealing any information beyond the validity of the statement itself. ZKData implements eight data readiness metrics: sample size, completeness, balance, outliers, relevancy, separability, discrimination, and uniqueness; these are encoded as zk-SNARK circuits, and is designed to support extensibility through the integration of additional metrics.
To handle datasets of arbitrary size, which cannot be directly encoded in a fixed-size circuit, the system partitions the data into fixed-size chunks, proves each chunk independently in parallel, and recursively aggregates the resulting proofs via a binary Incrementally Verifiable Computation tree into a single succinct root proof. Regardless of dataset cardinality, the final proof occupies exactly 10,944 bytes and can be verified by any third party in under 60 milliseconds.

Experiments on 9 real-world fairness datasets and a scalability benchmark covering datasets up to 200,000 rows show that proving time scales sub-linearly with dataset size: a 200x increase in rows yields only a 9x increase in wall-clock time, owing to parallel chunk proving and a logarithmically growing merge phase. 
To the best of our knowledge, ZKData is the first implementation of privacy-preserving data readiness auditing, and provides a practical foundation for trustworthy, regulation-compliant AI data governance.
\end{abstract}


\section{Introduction} % What is the research (real world) problem that the paper tries to address?

% What is an AI system?
% \IEEEPARstart{T}{he} EU AI Act~\cite{act2024eu} defines an \emph{\ac{AI}} system as
% \begin{quote}
%     \textit{''a machine-based system that is designed to operate with varying levels of autonomy and that may exhibit adaptiveness after deployment, and that, for explicit or implicit objectives, infers, from the input it receives, how to generate outputs such as predictions, content, recommendations, or decisions that can influence physical or virtual environments."}
% \end{quote}

% \ac{AI} systems have improved the quality of life across various domains, from healthcare to transportation~\cite{stone2022artificial}.
\IEEEPARstart{D}{espite} the rapid integration of \acf{AI} systems into high-stakes domains such as healthcare, finance, hiring, and content moderation~\cite{rudin2019stop,raghavan2020mitigating,gorwa2020algorithmic}, a series of well-documented failures has steadily eroded public confidence in these systems~\cite{taeihagh2025governance,alon2023human,ferrara2024genai}.
% What are the unexpected implications of AI systems? AI systems have been shown exhibiting unexpected behavior which they were not tested for? 

% A notable instance occurred when Amazon attempted to automate its recruitment process, only to find that the resulting tool was systemically biased against women. Because the model was trained on historical data from a male-dominated industry, it learned to penalize applications that referenced women's colleges or gender-specific organizations, eventually forcing the company to scrap the project \cite{cooper2018amazon}.

% studies of LinkedIn’s job recommendation algorithms have shown that male candidates may be favored over equally qualified female candidates, resulting in unequal job exposure~\cite{day2016linkedin}.

A primary concern involves the codification of prejudice within automated decision-making. For example, generative AI image tools such as DALL·E 2 and Stable Diffusion have been shown to reflect occupational stereotypes, more often associating men with high-status roles and women with lower-status professions~\cite{ananya2024aiimagebias}. This pattern of discrimination is also evident in the justice system via the COMPAS algorithm, a risk-assessment tool that was significantly more likely to misclassify black defendants as potential re-offenders compared to white defendants, illustrating how algorithmic ``neutrality" can mask deep-seated racial disparities \cite{brennan2009evaluating}. Beyond the scope of social bias, the operational reliability of \ac{AI} remains a significant legal and safety concern. For example, the Air Canada chatbot case highlighted the issue of ``hallucinations", where the system provided a traveler with fictitious bereavement discounts. The Canadian Civil Resolution Tribunal ultimately ruled that the airline could not distance itself from the errors of its automated agent, asserting that corporations remain legally liable for any misinformation by their AI \cite{yagoda2024airline}. Similarly, the global health crisis of COVID-19 exposed the technical fragility of predictive \ac{AI}; hundreds of models developed for patient triage were found to be unusable in clinical settings due to inadequate data quality and a lack of rigorous validation \cite{mahdawi2020s}. These failures share a common thread: without independent verification of the data and processes driving an \ac{AI} system, accountability is difficult to establish.

% Why does this happen? Many argue that one of the main reasons for such behavior comes from the "Garbage in, garbage out" saying. 
These failures trace back to the \textit{``garbage in, garbage out''} adage: input data quality directly determines output reliability~\cite{schmelzerAchillesHeelAI}. 
% What frameworks exists for data readiness assesment? 
Several frameworks for measuring data readiness have been proposed~\cite{hiniduma2025data,hiniduma2024ai,schelter2018automating,holland2020dataset}, yet all operate under the assumption of unrestricted data access as they assume either an internal team or a trusted auditor with direct access to the raw data or intermediate metric outputs~\cite{lucaj2023ai}.
In practice, privacy regulations and intellectual property concerns prevent auditors from accessing the very data they need to evaluate, blocking independent verification of fairness claims~\cite{zaccour2025access}.
Data access restrictions manifest through diverse yet systemic patterns across various sectors; for instance, legal frameworks such as GDPR impose significant constraints in healthcare through patient privacy protections and in finance or human resources via the restricted collection of special category demographic data~\cite{gdpr,andrus2021we}. Beyond legal mandates, organizational constraints, including resource scarcity~\cite{schiff2024emergence}, internal policy barriers~\cite{zaccour2025access}, and structural complexity~\cite{schiff2024emergence}, further inhibit a comprehensive auditing practice. 
Technical obfuscation methods such as anonymization and synthetic data generation can also degrade data quality, masking systemic disparities and yielding unreliable bias assessments~\cite{zaccour2025access}.

\begin{review}
To address this paradox, we propose ZKData, a system that leverages \acp{ZKP} to verify dataset quality properties while protecting private and sensitive semantic information contained in the raw dataset.
\end{review}
ZKData encodes eight data readiness metrics as arithmetic circuits and generates a succinct cryptographic proof that a dataset satisfies the claimed properties,
\begin{review}
without exposing the raw records beyond the metric outputs explicitly disclosed to the Auditor.
\end{review}
To overcome the fundamental ZKP constraint that circuit size must be fixed at compile time, the system decomposes datasets into fixed-size chunks, proves each chunk independently in parallel, and recursively aggregates the proofs via a binary Incrementally Verifiable Computation tree into a single root proof of constant size. The resulting proof occupies exactly 10{,}944 bytes and can be verified in under 60\,ms regardless of dataset cardinality.

The main contributions of this paper are:
\begin{itemize}
    \begin{review}
    \item An end-to-end system for auditing dataset quality while protecting private and sensitive semantic information contained in the raw records, requiring no access to raw data from the auditing party.
    \end{review}
    \item A recursive proof architecture based on binary IVC aggregation that handles datasets of arbitrary size while keeping proof size and verification time constant.
    \item Circuit implementations of eight data readiness metrics drawn from the Data Readiness for AI framework, covering completeness, balance, outliers, relevancy, separability, discrimination, uniqueness, and sample size.
    \begin{review}
    \item An empirical evaluation on real-world fairness datasets, a scalability benchmark, and controlled ablations of worker count and chunk size.
    \end{review}
\end{itemize}

The framework's implementation and experiments setup is available as a replication package online\footnote{\url{https://doi.org/10.5281/zenodo.23100242}}.

\section{Related Work}
\label{sec:related}

The use of \acp{ZKP} in artificial intelligence, commonly referred to as \ac{ZKML}, has primarily focused on verifying model inference and, more recently, training computations~\cite{scaramuzza2025engineering}. Other stages of the \ac{AI} lifecycle, including data acquisition and preprocessing, remain comparatively less explored. These stages include the verification of dataset design choices, preprocessing operations, and formal data-readiness assessments~\cite{amershi2019software}. ZKData focuses specifically on this dataset-level verification problem, independently of a downstream model or training procedure.

Several related approaches apply cryptographic verification to auditing and other stages of the machine-learning lifecycle. Waiwitlikhit et al.~\cite{waiwitlikhit2024trustless} introduce ZKAUDIT, a framework in which providers commit to private training data and model weights and prove that the committed model results from training on the committed dataset. Once these commitments are established, auditors can request the computation of arbitrary functions over the private dataset or model and receive the result together with a proof of its correct execution. ZKAUDIT therefore provides a general mechanism for trustless auditing of private ML assets, including copyright, censorship, and counterfactual audits. In contrast, ZKData does not require a model or training trace and instantiates the audited computations directly as concrete data-readiness metrics.

\begin{review}
Toreini et al.~\cite{toreini2024faas} propose Fairness as a Service (FaaS), an end-to-end verifiable and privacy-preserving framework for auditing algorithmic fairness. FaaS is explicitly model-agnostic and independent of a specific fairness metric, representing audit inputs through cryptographic constructions and using \acp{ZKP} to ensure the well-formedness of the protocol computations. Its verification target, however, is the fairness of outcomes produced by an ML system. ZKData instead evaluates intrinsic properties of the dataset itself, allowing the audit to take place independently of model training or deployment.

Masserova et al.~\cite{masserova2026audifair} similarly address privacy-preserving fairness auditing with AudiFair. Their framework combines cryptographic commitments and \acp{ZKP} to enable pre-deployment fairness certification while keeping proprietary models private and preventing a dishonest provider from manipulating the model or audit data to obtain a favorable result. AudiFair additionally addresses the transparent generation of the test data used for certification. While closely related in its auditing motivation, its verification target remains the fairness of a trained model, whereas ZKData focuses on general data-readiness properties of the dataset.

Recursive proofs have also been applied to the computationally intensive training stage. Abbaszadeh et al.~\cite{abbaszadeh2024kaizen} introduce Kaizen, a zero-knowledge proof-of-training system for deep neural networks. Kaizen combines optimized proofs for individual gradient-descent iterations with recursive proof composition, allowing the final proof size and verification cost to remain independent of the number of training iterations. This use of recursion is conceptually related to ZKData, but operates over a sequential training computation. ZKData instead uses recursive aggregation to combine independently proved dataset chunks, allowing a dataset whose cardinality exceeds the fixed geometry of a single circuit to be represented by one succinct root proof.
\end{review}
At the architectural level, Scaramuzza et al.~\cite{scaramuzza2025show} propose ZKMLOps, a modular framework for operationalizing \ac{ZKP}-based verification throughout MLOps pipelines. ZKMLOps separates auditing logic from specific cryptographic implementations and provides an orchestration layer through which different compliance statements can be integrated into an ML lifecycle. The framework therefore addresses how ZKP-based auditing can be systematically deployed, while leaving the definition and implementation of the verified computations to the user. ZKData is complementary to this perspective: it provides concrete dataset-level metric circuits and a proving architecture specifically designed for data-readiness auditing.

\begin{table}[t]
\begin{review}
\centering
\caption{Comparison with closely related privacy-preserving verification and auditing approaches. \checkmark: explicitly supported; $\times$: not supported by the proposed design; --: not a primary design target or not directly comparable.}
\label{tab:related_work}
\scriptsize
\setlength{\tabcolsep}{2.5pt}
\renewcommand{\arraystretch}{1.10}
\begin{tabularx}{\linewidth}{@{}l*{6}{>{\centering\arraybackslash}X}@{}}
\toprule
\textbf{Approach} &
\textbf{Dataset-property audit} &
\textbf{Readiness metrics} &
\textbf{Model-agnostic} &
\textbf{Recursive comp.} &
\textbf{Variable-card.\ aggr.} &
\textbf{E2E audit workflow} \\
\midrule
ZKAUDIT~\cite{waiwitlikhit2024trustless}
& \checkmark & $\times$ & $\times$ & $\times$ & -- & \checkmark \\
FaaS~\cite{toreini2024faas}
& $\times$ & $\times$ & \checkmark & $\times$ & -- & \checkmark \\
Kaizen~\cite{abbaszadeh2024kaizen}
& $\times$ & $\times$ & $\times$ & \checkmark & -- & $\times$ \\
ZKMLOps~\cite{scaramuzza2025show}
& -- & $\times$ & -- & -- & -- & \checkmark \\
AudiFair~\cite{masserova2026audifair}
& $\times$ & $\times$ & -- & $\times$ & -- & \checkmark \\
\midrule
\textbf{ZKData}
& \checkmark & \checkmark & \checkmark & \checkmark & \checkmark & \checkmark \\
\bottomrule
\end{tabularx}
\end{review}
\end{table}

\begin{review}
Table~\ref{tab:related_work} highlights that several individual elements employed by ZKData have appeared in prior work. 
\end{review}

\section{Foundations}
\label{sec:foundations}

% \subsection{Zero-Knowledge Proofs}
% What are the building blocks of the proving backend?

% What are ZKPs? (high level)
\ac{ZKP}s are cryptographic protocols that allow a \emph{prover} to convince a \emph{verifier} that a statement is true without revealing any information beyond the validity of the statement itself. In our context, the prover is the company processing the private dataset, while the verifier is the auditing third-party. A gentle introduction to the general idea behind \ac{ZKP}s is given by \cite{quisquater1989explain}.

% Who introduced first ZKP? Why we don't use them as they are then?
Goldwasser et al.~\cite{goldwasser2019knowledge} introduced the formal concept of \ac{ZKP}s and proved that any language in NP admits a \ac{ZKP}. The authors state that a protocol qualifies as ZKP if it satisfies three properties: \emph{completeness} (an honest prover always convinces the verifier), \emph{soundness} (a cheating prover cannot convince the verifier of a false statement), and \emph{zero-knowledge} (the verifier learns nothing beyond the truth of the statement itself). The original \ac{ZKP} constructions have two main limitations: interactive nature and high communication complexity, which make them impractical for deployment at scale.

The verification backend of our system relies on two primitives: \ac{zk-SNARK}s, a class of \ac{ZKP}s, and \ac{IVC}.

\subsection{zk-SNARKs}
\begin{figure}
    \centering
    \includegraphics[width=0.8\linewidth]{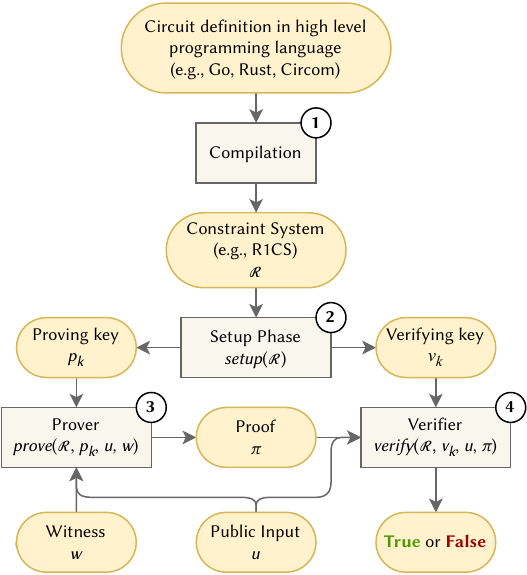}
    \caption{\textbf{The zk-SNARK pipeline}. A circuit written in a high-level language (e.g., Circom) is compiled into a constraint system $\mathcal{R}$ (e.g., R1CS). A one-time setup phase derives a proving key $p_k$ and verifying key $v_k$ from $\mathcal{R}$. The prover then takes the constraint system, $p_k$, a public input $u$ (the statement, i.e., what is being claimed, known to both parties), and a witness $w$ (the secret, i.e., the private information that makes the statement true, known only to the prover) to produce a proof $\pi$. The verifier checks $\pi$ against $u$ and $v_k$, learning nothing about $w$ beyond the fact that the prover knows it.}
    \label{fig:zk-snark}
\end{figure}

Bitansky et al.~\cite{bitansky2012extractable} introduced \ac{zk-SNARK}s as a response to these limitations. \ac{zk-SNARK}s draw on algebraic geometry and pairing-based cryptography to produce proofs that are both \emph{succinct} (constant or logarithmic in size), and \emph{non-interactive} (no back-and-forth communication needed between prover and verifier). These made \ac{ZKP} systems practical enough for deployment in domains such as blockchain and verifiable computation. Figure~\ref{fig:zk-snark} illustrates a high-level overview of the \ac{zk-SNARK} pipeline.

Despite their advantages, \ac{zk-SNARK}s share two fundamental limitations common to most ZKP protocols:
\begin{enumerate}
    \item The arithmetic circuit representing the computation must be fully determined at compile time, i.e. input size must be known and fixed before proof generation. This makes it impossible to handle computations over variable-length or unbounded inputs within a single proof.
    \item While it is possible to pad inputs to a fixed maximum circuit size, this approach is wasteful and quickly becomes impractical: time and space complexity of proof generation for large, complex circuits renders it infeasible for modern systems handling real-world workloads.
\end{enumerate}

\subsection{Incrementally Verifiable Computation}
A principled solution to these limitations is the adoption of the so-called Incrementally Verifiable Computation \ac{IVC}~\cite{valiant2008incrementally}. Rather than proving the entirety of a computation in a single monolithic proof, \ac{IVC} allows a prover to produce a sequence of proofs $\pi_1, \pi_2, \ldots, \pi_n$ where each $\pi_i$ attests to the correctness of the first $i$ steps of the computation and \textit{folds} the preceding proof into itself. The verifier only needs to check the final proof $\pi_n$, which has constant size regardless of the number of steps. This structure makes \ac{IVC} particularly well-suited for proving long-running or streaming computations, such as the one described in this work, where the total input is not known upfront and must be processed incrementally.

\begin{comment}
\section{Methodology}
\filippoin{WIP - Diagram with the 6 phases of DSR}

\begin{figure*}
    \centering
    \includegraphics[width=\textwidth]{imgs/methodology.drawio.pdf}
    \caption{Caption}
    \label{fig:methodology}
\end{figure*}

\subsection{Objectives Definition}
\filippoin{Requirements taken from 360 degrees view on data read, which metrics have been kept and why}

\subsection{Design and Development}
\filippoin{ZKP Protocol selection with repository mining (queries, numbers, etc), environment for development, libraries used, etc. }

\subsection{Demonstrations and Empirical Evaluation}
\filippoin{Demonstrations using the Individual fairness datasets from Roya applied to all the developed circuits, empirical evaluation using the simplest circuit to show how it scale with larger and larger datasets and varying chunk size, explain the experiment settings (laptop specs)}
\end{comment}
\section{Solution Design}
% What does the system do
The proposed system realizes a recursive \ac{ZKP} pipeline as a concrete instantiation of the \ac{IVC} paradigm. It is designed to verify dataset quality properties over arbitrarily large datasets in a scalable and privacy-preserving manner. The current implementation supports eight data readiness properties: \emph{balance}, \emph{completeness}, \emph{discrimination}, \emph{outliers}, \emph{relevancy}, \emph{sample size}, \emph{separability}, and \emph{uniqueness}.

\subsection{Design}
\label{sec:design}
% What design choice did we make? Properties and Protocol to use

\subsubsection{Selection of Data Readiness Properties}
% What properties did we choose and why?
The eight properties supported by the system are drawn from the Data Readiness for AI framework~\cite{hiniduma2025data} and were selected in accordance with the system's requirements for \emph{structured} data.
Several properties defined in the original framework were therefore excluded from consideration. Mislabeling and correctness metrics imply access to ground-truth annotations and label provenance, information that lies outside the scope of the dataset by itself. Data split ratio and data point impact rely on metadata regarding the configuration and execution of the associated \ac{AI} training pipeline. Timeliness is only applicable to datasets annotated with temporal metadata, and FAIR compliance relies on the broader data management infrastructure rather than to intrinsic dataset characteristics.
Duplicate values also cannot be reliably detected within the chunk/merge architecture of the proof system, as some data points may appear across multiple chunks and thus not being correctly identified.
\begin{review}
ZKData does not aim to establish the universal semantic validity of these metrics. Instead, it provides cryptographic assurance that the selected metric definition is computed correctly over the committed dataset. The suitability of a metric for a particular auditing context remains dependent on the underlying metric definition and application requirements.
\end{review}

% What protocol did we chose? How are they implemented?
The eight data readiness properties are described below. For each, the quantity computed by the circuit is defined in terms of a dataset of $N$ rows and $d$ feature columns, where $N = |\mathcal{D}|$ is provided as an explicit metadata field at ingestion time. All circuits operate on integer-encoded data: raw values $x_{i,j}$ at row $i \in \{1, \ldots, N\}$ and column $j \in \{0, \ldots, d-1\}$ are stored as $x_{i,j}^{\text{scaled}} = x_{i,j} \cdot f + \delta$, where $f$ is a fixed-point scaling factor and $\delta$ is an additive offset that ensures all encoded values are non-negative, enabling arithmetic over the circuit's prime field without sign complications. The inverse transform $x_{i,j} = \lfloor (x_{i,j}^{\text{scaled}} - \delta) / f \rfloor$ is applied inside circuits, wherever the original value must be recovered. Missing entries are represented by the reserved sentinel value $s = 2^{63} - 1$, chosen to lie strictly outside the valid encoded range of any expected input, and every circuit identifies missing cells by testing whether $x_{i,j}^{\text{scaled}} = s$. This fixed-point integer representation is preferred over floating-point arithmetic because floating-point operations, including addition, require expensive bit-level procedures such as exponent alignment and mantissa normalization that have no efficient encoding as arithmetic constraints over a prime field. Fixed-point integers, by contrast, map to field arithmetic directly and yield a constant, predictable precision across all encoded values, which is essential for the reproducibility and soundness of the proofs.

\paragraph{Sample Size}
Sample size refers to the total number of valid records in the dataset~\cite{alwosheel2018your}. The circuit attests to the row count of each chunk, and the merge layer accumulates these counts to produce the global total:
\begin{equation}
    N = \sum_{i=1}^{|\mathcal{D}|} 1
\end{equation}
This metric serves as a prerequisite for several others and allows downstream validation against minimum sample size requirements for a given machine learning task.

\paragraph{Completeness}
Completeness measures the proportion of non-missing values in the dataset~\cite{blake2011effects}. For each feature column $j \in \{0, \ldots, d-1\}$, the circuit counts the number of missing cells in the chunk:
\begin{equation}
    m_j = \sum_{i=1}^{N} \mathbf{1}\!\left[x^{\text{scaled}}_{i,j} = s\right]
\end{equation}
The per-column completeness rate is then $c_j = 1 - m_j / N$.

\paragraph{Balance}
Class balance quantifies the distribution of samples across class labels in a designated target column $t$~\cite{zhu2018lrid}. The circuit counts, for each class $k \in \{0, \ldots, C-1\}$, the number of rows assigned to that class:
\begin{equation}
    c_k = \sum_{i=1}^{N} \mathbf{1}\!\left[\left\lfloor \frac{x^{\text{scaled}}_{i,t} - \delta}{f} \right\rfloor = k\right]
\end{equation}
The resulting count vector $(n_0, \ldots, n_{C-1})$ can then be used to compute imbalance measures such as normalized entropy or the imbalance ratio.

\paragraph{Outliers}
Outlier detection identifies values that deviate significantly from the column distribution~\cite{rousseeuw2018anomaly}. For each column $j \in \{0, \ldots, d-1\}$, let $n_j$ denote the number of non-missing values, and let
\begin{equation}
    S_j = \sum_{\ell:\, x_{\ell,j}^{\text{scaled}} \neq s} x_{\ell,j}^{\text{scaled}}
\end{equation}
be the sum of non-missing scaled values in column $j$. The standard Z-score criterion flags a value $x_{i,j}$ as an outlier if $|x_{i,j} - \bar{x}_j| > z \cdot \sigma_j$, for a threshold $z = 3$. Since division is unreliable in integer constraint systems, the circuit uses an algebraically equivalent division-free formulation. A value at row $i$, column $j$ is flagged as an outlier if and only if:
\begin{equation}
    n_j \cdot \left(n_j\, x_{i,j}^{\text{scaled}} - S_j\right)^2
    > z^2 \cdot
    \sum_{\ell:\, x_{\ell,j}^{\text{scaled}} \neq s}
    \left(n_j\, x_{\ell,j}^{\text{scaled}} - S_j\right)^2
\end{equation}
where the summation on the right-hand side runs exclusively over non-missing entries, and $z = 3$.
%All squared terms are accumulated in 128-bit arithmetic to prevent overflow.

\paragraph{Relevancy}
Relevancy assesses whether a feature column carries sufficient variation to be informative for a learning task~\cite{li2017feature}. A column is considered irrelevant if its variance falls below a configurable threshold $\tau$. For each column $j \in \{0, \ldots, d-1\}$, let $n_j$ denote the number of non-missing values, $S_j$ the sum of non-missing scaled values as defined in the outliers metric, and $\bar{x}_j^{\text{scaled}} = \lfloor S_j / n_j \rfloor$ the integer mean. Since division inside the constraint system is avoided, the variance threshold condition is reformulated by multiplying both sides by $n_j$, yielding the irrelevancy flag
\begin{equation}
    \phi_j = \mathbf{1}\left[
        \sum_{i:\, x_{i,j}^{\text{scaled}} \neq s}
        \left(x_{i,j}^{\text{scaled}} - \left\lfloor\frac{S_j}{n_j}\right\rfloor\right)^2
        < n_j \cdot \tau
    \right]
\end{equation}
where $\phi_j = 1$ indicates that column $j$ is irrelevant, and $\phi_j = 0$ indicates enough variance for $j$ to be considered informative.

\paragraph{Separability}
Separability measures how well each feature column discriminates between two classes defined by a binary target column $t \in \{0, \ldots, d-1\}$~\cite{borsos2018dealing}. Let $C_0$ and $C_1$ denote the two classes, with $c_0 = |C_0|$ and $c_1 = |C_1|$ their respective sizes. The circuit computes an integer-arithmetic equivalent of the Fisher discriminant score. For each column $j$, the per-class sums and sums of squares of non-missing scaled values are defined as
\begin{equation}
    S_{k,j} = \sum_{i \in C_k} x_{i,j}^{\text{scaled}},
    \quad
    SS_{k,j} = \sum_{i \in C_k} \left(x_{i,j}^{\text{scaled}}\right)^2,
    \quad k \in \{0, 1\}
\end{equation}
with between-class and within-class scatter terms computed as
\begin{equation}
    B_j = (S_{1,j}\, c_0 - S_{0,j}\, c_1)^2
\end{equation}
\begin{equation}
    W_j = c_1(c_0 \cdot SS_{0,j} - S_{0,j}^2) + c_0(c_1 \cdot SS_{1,j} - S_{1,j}^2)
\end{equation}
The scaled Fisher score for column $j$ is then
\begin{equation}
    F_j = \begin{cases}
        10^6 & \text{if } W_j = 0 \text{ and } B_j > 0 \\
        \dfrac{B_j \cdot \lambda}{W_j} & \text{otherwise}
    \end{cases}
\end{equation}
where $\lambda = 10{,}000$ is a precision scaling constant, and the cap $F_j = 10^6$ when $W_j = 0$ and $B_j > 0$ indicates perfect class separation. This formulation is an exact integer-arithmetic equivalent of the classical Fisher criterion $(\mu_1 - \mu_0)^2 / (\sigma_0^2 + \sigma_1^2)$, avoiding any division in the circuit's inner loop.

\paragraph{Discrimination}
\begin{review}
Discrimination is measured through disparate
impact, a group fairness metric that
quantifies differences in positive outcome rates between demographic sub-groups~\cite{feldman2015certifying, caton2024fairness}.
\end{review} For a designated target column $t \in \{0, \ldots, d-1\}$ and a configurable threshold $\theta$, a row $i$ is labeled positive if its outcome value meets or exceeds $\theta$. For each non-target feature column $c \neq t$, a row $i$ is assigned to group $A$ if $x_{i,c}^{\text{scaled}} \neq \delta$, and to its complement group $B$ otherwise. \begin{review} The value encoded as $\delta$ thus defines a reference group ($B$), which
is compared against all remaining groups pooled together ($A$). This corresponds to
the binary variant of disparate impact~\cite{friedler2019comparative}, which applies
to both binary and multi-valued protected attributes. Individual groups can still be
compared against the reference by encoding each as a separate column during
preprocessing.
\end{review} The circuit computes the following sufficient statistics as public outputs:
\begin{equation}
    P^+ = \sum_{i=1}^{N} \mathbf{1}\left[x_{i,t}^{\text{scaled}} \geq \theta \cdot f +
    \delta\right]
\end{equation}
\begin{equation}
    A_c = \sum_{i=1}^{N} \mathbf{1}\left[x_{i,c}^{\text{scaled}} \neq \delta\right]
\end{equation}
\begin{equation}
    P_{A,c} = \sum_{i=1}^{N} \mathbf{1}\left[x_{i,c}^{\text{scaled}} \neq \delta
    \ \wedge\ x_{i,t}^{\text{scaled}} \geq \theta \cdot f + \delta\right]
\end{equation}
from which the complementary group statistics are derived outside the circuit as $B_c = N - A_c$ and $P_{B,c} = P^+ - P_{A,c}$. To avoid division inside the constraint system, the signed disparity between groups is expressed as the division-free quantity
\begin{equation}
    D_c = P_{A,c} \cdot B_c - P_{B,c} \cdot A_c
\end{equation}
whose sign and magnitude characterise the direction and degree of group disparity without requiring division. The statistical parity difference, recovered outside the circuit from the public outputs, is
\begin{equation}
    \Delta_c = \frac{P_{A,c}}{A_c} - \frac{P_{B,c}}{B_c}
\end{equation}
where a value of $\Delta_c = 0$ indicates statistical parity between the two groups.

\paragraph{Uniqueness}
Uniqueness estimates the number of distinct records in the dataset with respect to a set of quasi-identifier columns $\{q_0, \ldots, q_{L-1}\} \subseteq \{0, \ldots, d-1\}$, quantifying re-identification risk~\cite{sweeney2002k}. The circuit implements the HyperLogLog (HLL) algorithm~\cite{flajolet2007hyperloglog} with $m = 2^p$ registers, where $p = 8$ bits are used for register addressing, yielding $m = 256$ registers. For each row $r \in \{1, \ldots, N\}$, the quasi-identifier tuple $(x_{r,q_0}^{\text{scaled}}, \ldots, x_{r,q_{L-1}}^{\text{scaled}})$ is hashed via Poseidon2 to produce a 254-bit value $h_r$. The $p$ least-significant bits of $h_r$ select a register index $\text{idx}_r \in \{0, \ldots, m-1\}$, and the rank $\rho_r$ is defined as the position of the first 1-bit (1-indexed) in the remaining upper $254 - p$ bits of $h_r$. Inside the circuit, each register $M_b$ stores the maximum rank observed among all rows assigned to it:
\begin{equation}
    M_b \leftarrow \max(M_b,\ \rho_r)
\end{equation}
for all $r \text{ such that } \text{idx}_r = b,\; b \in \{0, \ldots, m-1\}$.
The register array $(M_0, \ldots, M_{m-1})$ is exposed as a public output. Outside the circuit, the global cardinality estimate is recovered from the public register array as
\begin{equation}
    \hat{n}_{\text{unique}} = \alpha_m \cdot m^2 \cdot
    \left(\sum_{b=0}^{m-1} 2^{-M_b}\right)^{-1}
\end{equation}
where $\alpha_m = \alpha_{256} \approx 0.7213$ is the standard HLL bias correction constant~\cite{flajolet2007hyperloglog}, and the estimate $\hat{n}_{\text{unique}}$ is not computed inside the circuit but derived in a post-processing step applied to the verified public outputs.

\subsection{Protocol Selection}
\subsubsection{Selecting a ZKP Protocol}

To select a suitable \ac{ZKP} protocol for the implementation, a repository mining study~\cite{kagdi2007survey} was conducted on GitHub. The search query targeted repositories related to zero-knowledge proofs using the terms \texttt{"zero-knowledge proof"}, \texttt{"zkp"}, \texttt{"zksnark"}, and \texttt{"zk-snark"}, filtered to repositories with more than 100 stars to ensure a minimum level of community adoption. The 200 most starred results were retrieved via the GitHub API, yielding 132 unique repositories after deduplication.

Each repository was then screened against a set of inclusion and exclusion criteria. A repository was included if it provided a ready-to-use, plug-and-play protocol or language with complete and up-to-date documentation, was actively maintained (last commit within the last 12 months or in a production-ready state), and was written in English. Repositories were excluded if they were not a proving backend (e.g., tutorials, assignments, curated lists, or non-English resources), if they implemented a virtual machine rather than a circuit-level framework, if they required interactive proofs (which are incompatible with the non-interactive requirement of the system), or if they involved multi-party or collaborative computation. Applying these criteria eliminated 120 repositories: 66 were outdated or unmaintained, 34 were out of scope (application-level or cryptographic utility libraries), 6 implemented \ac{zkVM}, 4 were tutorial repositories, 4 were circuit compilers without a bundled backend, 3 were curated lists, and 1 each fell under assignment, interactive proof, and non-English categories. This left 12 candidate frameworks:
\texttt{snarkjs}~\cite{iden3_snarkjs},
\texttt{libsnark}~\cite{sciprlab_libsnark},
\texttt{Cairo}~\cite{starkware_cairo},
\texttt{gnark}~\cite{botrel2025gnark},
\texttt{Noir}~\cite{aztec_noir},
\texttt{Spartan}~\cite{setty2019spartan},
\texttt{o1js}~\cite{o1labs_o1js},
\texttt{Constantine}~\cite{ratsim_constantine},
\texttt{Lurk}~\cite{amin2023lurk},
\texttt{Groth16} (arkworks)~\cite{groth2016size,arkworks_groth16},
\texttt{Spartan2}~\cite{microsoft_spartan2},
and a second \texttt{Lurk} variant~\cite{amin2023lurk}.

Among these candidates, Noir was selected based on three differentiating properties. First, Noir is a domain-specific language designed specifically for writing ZKP circuits at a high level of abstraction, hiding the underlying constraint system (ACIR) from the developer. This substantially reduces the engineering effort compared to lower-level frameworks such as \texttt{libsnark} (raw R1CS in C++) or \texttt{gnark} (Go), in which every constraint must be manually expressed. Second, and most critically for this work, Noir provides native support for recursive proof verification: a Noir circuit can verify a UltraHonk proof generated by another Noir circuit using the \texttt{verify\_honk\_proof\_non\_zk} primitive, enabling the binary-tree aggregation architecture described in this Section. This recursive composability is not available, or is significantly more complex to achieve, in the majority of the screened candidates. Third, Noir is actively maintained by Aztec Protocol and ships with a tightly integrated proving backend, Barretenberg~\cite{aztecprotocol_barretenberg}, which implements the UltraHonk proof system and provides both a native CLI (\texttt{bb}) and a WebAssembly-compiled JavaScript interface (\texttt{@aztec/bb.js}). The latter enables the orchestration layer to be implemented entirely in TypeScript, running in Node.js, without requiring foreign-function interface bindings to native libraries.

\begin{figure*}
    \centering
    \includegraphics[width=0.68\textwidth]{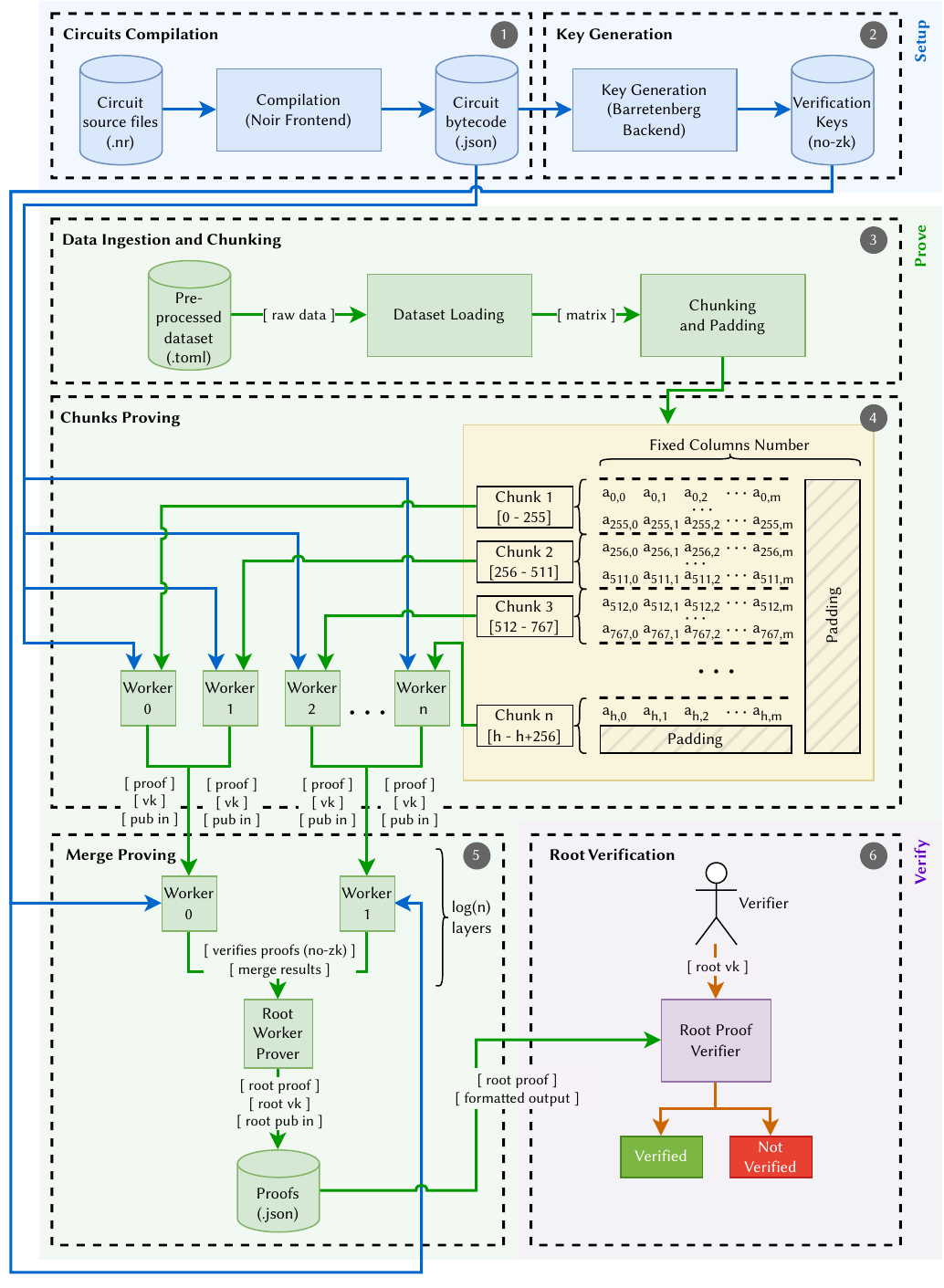}
    \caption{The \textcolor{drawio-blue}{\textbf{Setup}} phase compiles circuits and generates keys. The \textcolor{drawio-green}{\textbf{Prove}} phase  partitions the dataset into fixed-size chunks, generates a proof for each chunk in parallel, and recursively aggregates them via a binary-tree merge to produce a single root proof. The \textcolor{drawio-purple}{\textbf{Verify}} phase checks the root  proof in constant time, attesting to the correctness of the metric computation  over the full dataset without revealing the underlying data.}
    \label{fig:flow}
\end{figure*}

\subsection{System's Execution Flow} \label{sec:system_exe_flow}
The system's execution flow consists of three macro-phases: the \textcolor{drawio-blue}{\textbf{Setup}}, the \textcolor{drawio-green}{\textbf{Prove}} phase and the \textcolor{drawio-purple}{\textbf{Verify}} phase. These three phases are then further divided into sequential steps, that are explained in the following sections. The overall flow is depicted in Figure~\ref{fig:flow}.

\subsubsection{Setup Phase}
The \textcolor{drawio-blue}{\textbf{Setup}} phase is an offline, one-time process consisting of two sequential sub-phases: circuit compilation and key generation. Because all circuits operate on fixed-size data chunks of a predetermined, compile-time constant size $C$, the pipeline can partition any input dataset of arbitrary cardinality at proving time without recompilation.

In the \coloredcircle{1}{drawio-gray}{white}circuit compilation phase, circuit descriptions, written in Noir, a domain-specific language with
Rust-like syntax for arithmetic constraints over a prime field, are compiled into an \ac{ACIR}, a vendor-agnostic bytecode consumed by the Barretenberg backend to instantiate an UltraHonk proof system~\cite{gabizon2019plonk}. Compile-time constants (like chunk size $C$, maximum feature count $F$, and other metrics-specific values) are injected into the circuit sources from a central configuration file prior to compilation.

Each metric is associated with a \emph{chunk circuit} and a \emph{merge circuit}, together realising an instance of \ac{IVC}~\cite{valiant2008incrementally}. The chunk circuit takes a padded $C \times F$ data matrix as private input, computes metric-specific summary statistics, and outputs a fixed-length public array containing a Poseidon2 commitment to the data, the covered chunk index range $[\mathit{start}, \mathit{end})$, and the statistics. The merge circuit accepts two child proof artefacts and natively verifies both in-circuit via recursive SNARK composition~\cite{bowe2019halo}, enforces contiguity of the children's index ranges, aggregates their statistics, and chains their commitments via Poseidon2, producing an output in the same format as the chunk circuit and enabling uniform application across every level of the binary aggregation tree. All circuits are compiled under the no-ZK verifier mode and their ACIR artefacts persisted to disk.

The \coloredcircle{2}{drawio-gray}{white}key generation phase generates a \emph{proving key} and \emph{verification key} for each compiled circuit via the Barretenberg backend under the UltraHonk proof system.
The proving key enables proof generation for any valid witness, while the verification key encodes the circuit's structural fingerprint for proof checking.
Since the merge circuit must bind child proofs to the correct circuit, key generation also produces a \emph{verification key hash}, a Poseidon2 digest of the verification key, used to prevent proof substitution. All artefacts are written to disk and remain valid for any dataset, as they depend solely on the circuit constraints and the universal reference string.

\subsubsection{Proving Phase}

\begin{review}    
The \textcolor{drawio-green}{\textbf{Prove}} phase takes as input the \ac{ACIR} and the keys produced during the setup, together with a preprocessed dataset, and produces a single root proof attesting to the correctness of the selected metric over the full dataset. Before an audit query is issued, the data provider commits to the dataset to be audited by computing its Poseidon2 root commitment $c_{\mathcal{D}}$ and making it available to the Auditor. During proof generation, the commitment is recomputed from the private chunks and propagated through the recursive aggregation tree, allowing the Auditor to verify that the final proof refers to the dataset identified before the audit query rather than to a selectively chosen witness. The proving phase unfolds across three sequential sub-phases: Data Ingestion and Chunking, Chunk Proving, and Merge Proving.
\end{review}

In the \coloredcircle{3}{drawio-gray}{white}data ingestion and chunking phase, the dataset is given as a structured file encoding a matrix of $N$ rows and $d$ feature columns alongside four metadata fields: the total row and column counts $N$ and $d$, the fixed-point scaling factor $f$, and the additive offset $\delta$. As discussed in Section~\ref{sec:design}, all matrix values are pre-encoded as integers $x^{\text{scaled}}_{i,j} = x_{i,j} \cdot f + \delta$ prior to this phase, so the pipeline ingests values in their encoded form without performing any numerical transformation. Missing entries are represented by the reserved sentinel $s = 2^{63} - 1$, a value chosen to lie outside any valid encoded range for the expected data; every circuit identifies missing cells by testing $x^{\text{scaled}}_{i,j} = s$.
Once the file is parsed and the $N \times d$ integer matrix is loaded into memory, the pipeline partitions it into $K = \lceil N / C \rceil$ contiguous, non-overlapping chunks of $C$ rows each, where $C$ is the compile-time constant fixed at circuit compilation. For the final chunk, if $N$ is not a multiple of $C$, only $N \bmod C$ rows carry valid data and the remainder are padding. Each chunk is then represented as a uniform $C \times F$ matrix: rows beyond the valid count are zero-filled, and feature columns beyond $d$ are zero-padded up to the compile-time maximum $F$. Zero-padding is safe because the circuit receives the exact count of valid rows and columns as explicit metadata fields, and uses those counts to gate all per-row and per-column computations, ensuring that padded cells do not contribute with spurious signal to the metric statistics. The resulting matrix, together with the chunk's positional index $k \in \{0, \ldots, K-1\}$, its valid row count, and the encoding parameters $f$ and $\delta$, constitute the complete private witness passed to the chunk circuit in the subsequent sub-phase.

In the \coloredcircle{4}{drawio-gray}{white}chunk proving phase, for each of the $K$ chunks, the pipeline generates an independent \ac{ZKP} following the \ac{zk-SNARK} pipeline of Figure~\ref{fig:zk-snark}. The Noir interpreter executes the chunk circuit on the padded $C \times F$ matrix and its metadata to derive a \emph{witness}, a complete assignment of all circuit variables satisfying the arithmetic constraints. The Barretenberg backend then produces a UltraHonk proof $\pi_k$ under the no-ZK verifier target. In addition to the proof itself, the backend computes the \emph{recursive proof artefacts}: the verification key expressed as an array of field elements $\mathsf{vk}_k^{\text{fields}}$ and its Poseidon2 digest $h_k$. These two quantities are required because the merge circuit must receive the child verification key as an explicit private input and bind it to the expected circuit identity via its hash. The tuple $(\pi_k,\, \mathsf{vk}_k^{\text{fields}},\, h_k,\, \mathbf{u}_k)$, where $\mathbf{u}_k$ is the public output array, constitutes the proof artefact for chunk $k$.
All $K$ chunk proving tasks are dispatched simultaneously across the worker pool. Each worker is an independent child process hosting a dedicated Barretenberg WebAssembly instance; this isolation is necessary because the Barretenberg runtime maintains a global WASM memory state and cannot be shared safely across concurrent tasks. The pipeline collects all $K$ artefacts once every worker has completed, then proceeds to the Merge Proving sub-phase. In the degenerate case $K = 1$, the single chunk artefact is promoted directly to root, with the verifier target set to \texttt{evm} rather than \texttt{noir-recursive-no-zk}, and no merge phase is executed.

In the \coloredcircle{5}{drawio-gray}{white}merge proving phase, the $K$ chunk artefacts are reduced to a single root proof through an iterative binary-tree aggregation. At each level $\ell$, the artefacts from the previous level are paired sequentially: for each pair $(\alpha_\text{left}, \alpha_\text{right})$, the merge circuit receives the two proof artefacts as its private witness, verifies both in-circuit, enforces the contiguity of their index ranges, and aggregates their public outputs into a fresh artefact $\alpha_\text{merged}$. If the level contains an odd number of artefacts, the unpaired one is carried forward to the next level unchanged. The artefact count is therefore reduced by approximately half per level, and the process terminates after $\lceil \log_2 K \rceil$ levels. Workers are re-initialised at the start of this phase to reclaim WASM heap memory consumed during chunk proving, and merge tasks within each level are again dispatched in parallel across the pool.
The final merge is distinguished by the \texttt{isRoot} flag, which switches the verifier target from \texttt{noir-recursive-no-zk} to \texttt{evm}. The Barretenberg backend additionally serialises the verification key for this terminal proof. The resulting root artefact, comprising $\pi_\text{root}$, the serialised verification key, and the public output array $\mathbf{u}_\text{root}$, covers the full dataset ($\mathit{start} = 0,\; \mathit{end} = K$) and is written to disk. The globally aggregated metric statistics encoded in $\mathbf{u}_\text{root}$ are subsequently decoded in a post-processing step to produce the final human-readable result.

\subsubsection{Verification Phase}

The \textcolor{drawio-purple}{\textbf{Verify}} \coloredcircle{6}{drawio-gray}{white}phase can be executed by any party holding the root artefact comprising $\pi_\text{root}$, $\mathbf{u}_\text{root}$, and the serialised verification key, without access to the dataset or the compiled circuit. The verifier instantiates a UltraHonk verifier backend and checks that $\pi_\text{root}$ is a valid proof for $\mathbf{u}_\text{root}$ under the provided key. This is a purely cryptographic operation whose cost is constant with respect to the dataset size.
\begin{comment}
A positive outcome attests, by the soundness property~\cite{goldwasser2019knowledge}, that the metric statistics in $\mathbf{u}_\text{root}$ were computed correctly over a dataset whose Poseidon2 commitment matches $x_\text{hash}$, while the zero-knowledge property guarantees that no information about the underlying data is leaked beyond the metric values themselves.
\end{comment}
\begin{review}
A positive outcome attests, by the soundness property~\cite{goldwasser2019knowledge}, that the metric statistics in $\mathbf{u}_\text{root}$ were correctly computed over the private dataset committed by the proof. The Verifier additionally checks that the dataset commitment contained in $\mathbf{u}_\text{root}$ matches the pre-established commitment $c_{\mathcal{D}}$. Consequently, successful verification binds the reported metric values to the dataset identified before the audit query, rather than to an arbitrary private witness selected by the Prover. By the zero-knowledge property~\cite{goldwasser2019knowledge}, the proof reveals no information about the private dataset beyond the disclosed public outputs.
\end{review}

A negative outcome provides no assurance: the reported statistics must be considered untrustworthy.

\begin{figure*}
    \centering
    \includegraphics[width=0.9\textwidth]{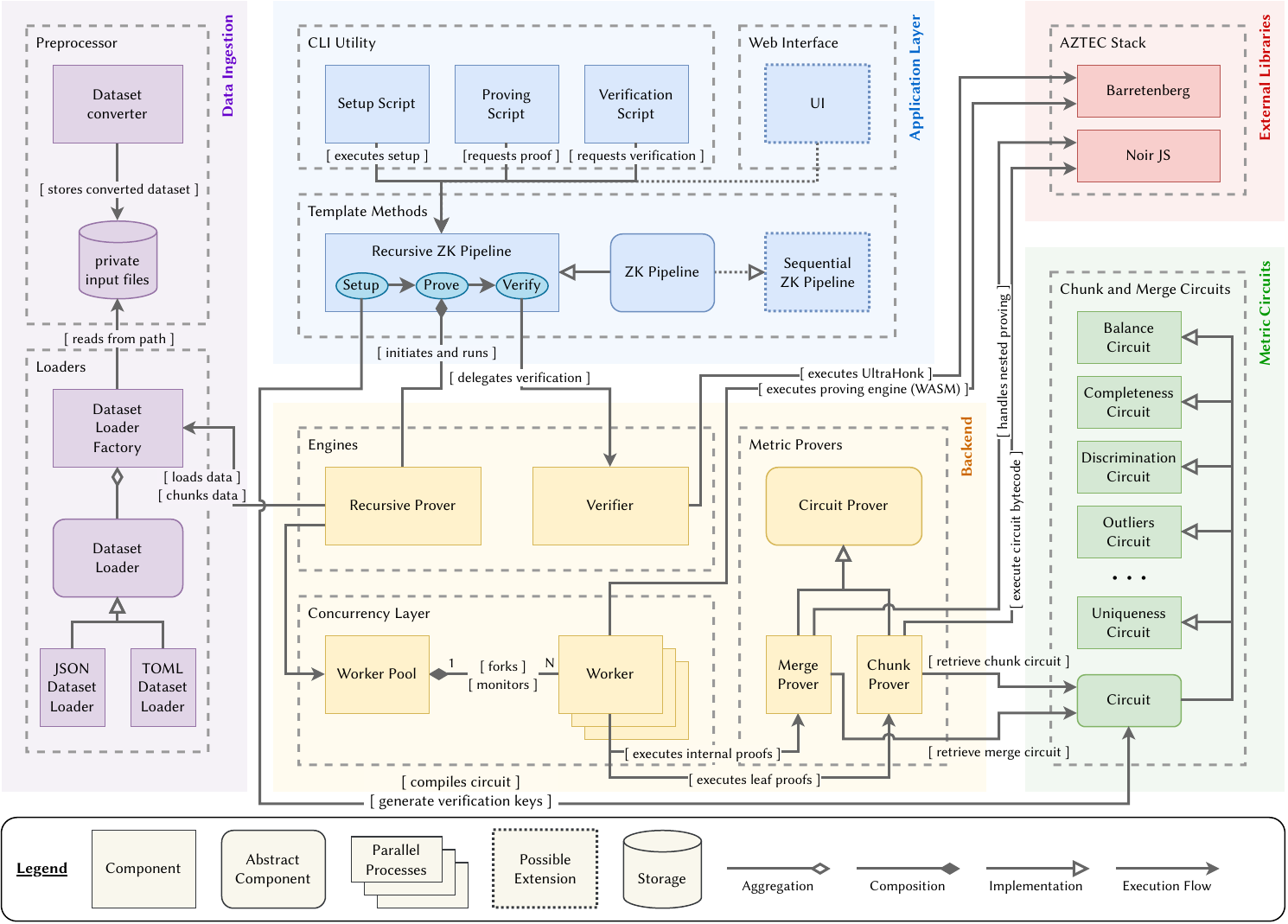}
    \caption{The system's five-layer architecture.
    The \textcolor{drawio-purple}{\textbf{Data Ingestion}} layer preprocesses the dataset and exposes it through an extensible loader factory supporting multiple input formats.
    The \textcolor{drawio-blue}{\textbf{Application Layer}} provides CLI entry points for setup, proving, and verification, allowing an integration with other UI interfaces, such as a Web UI; all components interact with the backend through the abstract \texttt{ZKPipeline} interface.
    The \textcolor{drawio-gold}{\textbf{Backend}} orchestrates the recursive workflow: a recursive prover coordinates a concurrent worker pool for parallel chunk and merge proving, while a dedicated verifier handles proof checking.
    The \textcolor{drawio-red}{\textbf{External Libraries}} layer encapsulates the Aztec cryptographic stack---specifically featuring Barretenberg and Noir JS---which execute the compiled WASM circuit bytecode.
    The \textcolor{drawio-green}{\textbf{Metric Circuits}} layer includes the metric-specific chunk and merge circuit pairs, each compiled to ACIR artefacts during setup and referenced by the backend at proving time.}
    \label{fig:architecture}
\end{figure*}

\subsection{Architecture Details}
\label{sec:architecture-details}

The system is organized into five conceptual layers depicted in Figure~\ref{fig:architecture}: a \emph{Data Ingestion Layer} responsible for format normalization and preprocessing, an \emph{Application Layer} providing user-facing entry points, a \emph{Backend Layer} orchestrating the proving and verification workflow, an \emph{External Libraries Layer} wrapping the Aztec cryptographic stack, and a \emph{Metric Circuits Layer} housing the compiled circuits. This layering enforces a separation of concerns: each layer exposes an interface to its neighbors and can be extended or replaced independently. The following subsections detail the two key architectural properties of the system: extensibility through abstraction boundaries at each layer interface, and performance through parallel execution and adaptive resource management.

\subsubsection{Extensibility}

\paragraph{Metric Circuit Extensibility}
Each data readiness property is encapsulated in a concrete subclass of the abstract \texttt{Circuit} class, which mandates three elements: a unique metric \texttt{name}, the number of public output field elements \texttt{pubOutputLen}, and a \texttt{formatResults} method for decoding the proof's public output array into human-readable statistics. A factory function dispatches on the metric name string and returns the appropriate \texttt{Circuit} instance, registering a new property requires only implementing the subclass and adding a single case to this dispatch. Compile-time constants such as chunk size, maximum feature count, and metric-specific parameters are injected into the Noir circuit sources from a centralized environment file prior to compilation and read back by the orchestration layer at runtime, ensuring that circuit constraints and orchestration logic remain synchronized without hard-coded duplication.

\paragraph{Dataset Loader Extensibility}
Dataset ingestion is decoupled from the proving pipeline via the \texttt{IDatasetLoader} interface, which requires implementors to declare the file extensions they want to handle. A \texttt{DatasetLoaderFactory} maintains an ordered registry and delegates to the first matching loader. Currently, TOML (the Noir native input format) and JSON loaders are registered. Supporting additional formats such as CSV, Parquet, or domain-specific schemas requires only implementing the interface and inserting the new loader into the registry, with no changes to the proving pipeline.

\paragraph{Pipeline Backend Extensibility}
The application layer is isolated from the backend through the \texttt{ZKPipeline} interface, which exposes the three lifecycle methods \texttt{setup()}, \texttt{prove()}, and \texttt{verify()}. The CLI scripts and any future web interface depend exclusively on this contract. The current backend, \texttt{RecursiveZKPipeline}, instantiates the full recursive aggregation pipeline; an alternative backend, for instance a sequential pipeline for deterministic debugging or one targeting a different proof system, can be substituted by providing a conforming implementation without modifying any user-facing component.

\subsubsection{Parallelization and Resource Management}

\paragraph{Worker Pool Sizing}
Chunk proving and merge proving tasks are executed in parallel by a fixed pool of $W$ independent Node.js child processes. The pool size is determined at startup by:
\begin{equation}
    W = \min\!\left(\left\lfloor \frac{M_{\text{total}} - M_{\text{reserved}}}{M_{\text{worker}}}\right\rfloor,\; C_{\text{cpu}}\right)
    \label{eq:worker-count}
\end{equation}
where $M_{\text{total}}$ is the host's total physical memory, $M_{\text{reserved}}$ is reserved for the operating system and parent process, $M_{\text{worker}}$ is the per-worker WASM heap budget, and $C_{\text{cpu}}$ caps the count to prevent hyperthreading saturation.

\paragraph{Worker Isolation and Initialization}
Each worker is a forked child process with its own Barretenberg WebAssembly instance. Process isolation is necessary because the Barretenberg runtime maintains global WASM memory state that cannot be safely shared across concurrent threads. Workers undergo a two-phase initialization handshake: the process signals \texttt{READY} after Barretenberg loads, receives a metric-specific \texttt{INIT} message to load both the chunk and merge circuit bytecodes, and issues a second \texttt{READY} only once circuit loading completes. Tasks are then dispatched after this second handshake.

\paragraph{Adaptive Thread Allocation}
During the chunk proving phase, each worker is assigned a single Barretenberg thread to maximize the number of simultaneously proved chunks. During the merge phase, where tasks are fewer but more computationally intensive, the scheduler dynamically adjusts the thread count per dispatched task. At dispatch time, the estimated concurrency is $\hat{c} = \max(\lvert \mathcal{A} \rvert + \lvert \mathcal{Q} \rvert + 1,\; 1)$, where $|\mathcal{A}|$ and $|\mathcal{Q}|$ denote the number of currently active tasks and queued tasks respectively. The thread count assigned to the task is then:
\begin{equation}
    t = \max\!\left(1,\; \left\lfloor \frac{C_{\text{cpu}}}{\hat{c}} \right\rfloor\right)
    \label{eq:thread-alloc}
\end{equation}
This heuristic distributes available CPU cores proportionally across concurrently active workers, reducing per-proof latency when the pool becomes underloaded as the aggregation tree converges toward the root.

\begin{review}
\subsection{Threat Model and Security Scope}
\label{sec:threat-model}

ZKData considers two primary entities: a \emph{Prover} $\mathcal{P}$ and a \emph{Verifier} $\mathcal{V}$.

\begin{description}
\item[\textbf{Prover}]: The Prover $\mathcal{P}$ is the data provider and holds the private dataset $\mathcal{D}$. It executes the proving pipeline, including chunk proof generation and recursive aggregation, and provides the resulting root artefact to the Verifier. The Prover is considered untrusted with respect to the claimed metric values and may attempt to manipulate inputs, intermediate results, or the circuit used for proving. ZKData does not establish the provenance or factual correctness of $\mathcal{D}$; it only proves properties of the dataset supplied to and bound by the proving computation.

\item[\textbf{Verifier}]: The Verifier $\mathcal{V}$, or Auditor, is an independent honest-but-curious party. It follows the verification protocol correctly but may attempt to infer information about $\mathcal{D}$ from the proof and disclosed outputs. A metric claim is accepted only if the root proof verifies against the expected circuit and verification key. Since verification is non-interactive, any party holding the public artefacts may act as a Verifier.
\end{description}

The setup phase may be executed by the data provider or by an independent authority. In either case, the Verifier must know or authenticate the expected circuit identity and corresponding verification key independently of the proof received from the Prover.

\paragraph{Protocol statement} For a selected data-readiness metric, successful verification of $\pi_{\mathrm{root}}$ establishes that the disclosed metric statistics were produced by the specified ZKData circuit from private inputs bound to the dataset commitment contained in the root output. It does not establish that the committed dataset corresponds to an external authoritative source or that its records were not altered before proving.
ZKData does not independently prove that the committed dataset was subsequently consumed by an external training pipeline; when such a guarantee is required, the same dataset commitment must be bound to the training process by the surrounding MLOps or data-governance infrastructure.

\paragraph{Public and private information} Public information includes the root proof $\pi_{\mathrm{root}}$, the root public-output vector $\mathbf{u}_{\mathrm{root}}$, the verification key or its authenticated identifier, and the parameters required to interpret the computation, including the selected metric, dataset dimensions, fixed-point parameters, and circuit configuration. Depending on the metric, the public outputs may include class counts, missing-value counts, or the HyperLogLog register array, together with the Poseidon2 commitment. The raw dataset, padded chunk matrices, and intermediate recursive proof artefacts remain private.

\paragraph{Security assumptions} ZKData relies on the computational soundness and zero-knowledge properties of UltraHonk, the collision resistance of Poseidon2, and correct setup and key distribution. Encoding parameters and circuit bounds are assumed to prevent unintended finite-field wrap-around~\cite{kolozyan2026language}. Structural metadata such as valid-row counts and dataset dimensions must also be constrained consistently so that padded or omitted rows cannot influence the reported statistics.

\paragraph{Adversarial behaviour and guarantees} A malicious Prover may attempt to report statistics that do not correspond to its private witness, substitute intermediate proofs, or combine inconsistent chunks. Under the soundness of the proving system and the constraints enforced by the recursive merge circuits, such manipulations cause verification to fail. The missing-value sentinel is treated only as an encoding convention: if a provider deliberately modifies records before proving, this remains outside the cryptographic guarantee and falls under the dataset-provenance limitation.

We assume an honest-but-curious Verifier who follows the verification protocol correctly but may attempt to infer sensitive information about the underlying dataset from the publicly available proof and metric outputs. The zero-knowledge property ensures that the proof itself reveals no information about the private witness beyond the public statement. However, the disclosed metric outputs may reveal aggregate properties of the dataset. ZKData therefore protects the raw records and undisclosed intermediate values, while assuming that the Auditor is authorised to access the statistics explicitly released as part of the audit.
\end{review}

\section{Experimental Evaluation}
\label{sec:evaluation}

\begin{review}
We evaluate the system along three dimensions: (i)~a \emph{demonstration study} that applies all eight metric circuits to a diverse collection of real-world fairness-related datasets, (ii)~a \emph{scalability benchmark} that measures proving time as dataset size increases, and (iii)~an \emph{ablation study} that evaluates the effects of worker count and chunk size on total proving time and phase-level performance.
\end{review}

All experiments were executed on a single Unix-based machine equipped with a 14-core ARM processor (10 performance and 4 efficiency cores) and 48\,GB of unified memory. The demonstration study uses a chunk size of $C=256$ rows and up to $W=10$ parallel workers. The scalability benchmark and ablation study use experiment-specific configurations, described in their respective subsections.

\subsection{Demonstrations on Fairness Datasets}
\label{sec:datasets}

To demonstrate the generality of the approach, we select nine publicly available datasets that are widely used in the fairness and algorithmic accountability literature. Table~\ref{tab:datasets} summarises their characteristics.
The datasets span a broad range of domains, including finance, healthcare, criminal justice, and vary considerably in size (from 398 to 60{,}843 rows) and dimensionality (from 7 to 28 columns).

\begin{table*}[t]
\centering
\caption{Datasets used in the demonstration study.}
\label{tab:datasets}
\footnotesize
\begin{tabularx}{\linewidth}{llrX}
\toprule
\textbf{Dataset} & \textbf{Rows $\times$ Cols} & \textbf{Ref.} & \textbf{Description} \\
\midrule
Adult           & 48{,}842 $\times$ 15 & \cite{uci_adult}            & Census income dataset; records demographic and employment attributes (age, occupation, education, race, gender) with a binary income label ($\leq$50K / $>$50K). \\
Auto MPG        & 398 $\times$ 9       & \cite{uci_auto_mpg}         & Fuel consumption data for car models from the 1970s--80s; features include cylinders, displacement, horsepower, weight, acceleration, model year, and origin. \\
Bank Marketing  & 4{,}521 $\times$ 17  & \cite{moro2014bank}         & Records from a Portuguese bank's telemarketing campaigns; attributes cover client demographics, financial status, and contact history, with a binary subscription outcome. \\
COMPAS          & 60{,}843 $\times$ 28 & \cite{angwin2016compas}     & Recidivism risk assessments produced by the COMPAS tool for defendants in Broward County, FL; includes demographic data (sex, ethnicity), legal status, and algorithmic risk scores. \\
Pima Diabetes   & 768 $\times$ 9       & \cite{smith1988pima}        & Medical records of Pima Indian women; features include glucose level, BMI, insulin, blood pressure, and age, with a binary diabetes diagnosis outcome. \\
German Credit   & 1{,}000 $\times$ 10  & \cite{uci_german_credit}    & Credit risk records of German bank customers; attributes include age, sex, job type, housing, savings and checking account status, credit amount, duration, and purpose. \\
Insurance       & 1{,}338 $\times$ 7   & \cite{kaggle_insurance}     & Medical insurance cost data; features are age, sex, BMI, number of children, smoker status, and region, with individual annual insurance charges as the target. \\
Life Expectancy & 2{,}938 $\times$ 22  & \cite{who_life_expectancy}  & WHO panel data across 193 countries (2000--2015); includes health indicators (mortality, immunisation rates, BMI, HIV/AIDS prevalence), economic indicators (GDP, expenditure), and schooling. \\
UCI Credit Card & 30{,}000 $\times$ 25 & \cite{yeh2009comparisons}   & Credit card client data from a Taiwanese bank; records demographic attributes (sex, education, marriage, age), monthly payment history, bill amounts, and a binary default payment indicator. \\
\bottomrule
\end{tabularx}
\end{table*}

\subsubsection{Results}
\label{sec:results}

Each dataset was processed through all eight metric circuits. Table~\ref{tab:proving_times} reports the end-to-end proving time for every dataset--metric pair. Entries marked ``NA'' indicate that the metric is not applicable to the given dataset. To validate correctness, the public outputs of each proof were cross-checked against reference values computed independently with standard Python scripts over the original datasets.

\begin{table*}[t]
\centering
\caption{E2E proving time (minutes\,:\,seconds) per dataset and metric circuit. ``NA'' denotes metrics that are not applicable to the dataset.}
\label{tab:proving_times}
\footnotesize
\begin{tabular}{l rrrrrrrr}
\toprule
\textbf{Dataset} & \textbf{Balance} & \textbf{Completeness} & \textbf{Discrimination} & \textbf{Outliers} & \textbf{Relevancy} & \textbf{Sample Size} & \textbf{Separability} & \textbf{Uniqueness} \\
\midrule
Adult            & 9m\,52s  & 9m\,45s  & 15m\,19s  & 31m\,35s  & 31m\,20s  & 7m\,40s  & 29m\,13s  & 34m\,34s  \\
Auto MPG         & NA       & 10s      & NA        & 1m\,07s   & 1m\,09s   & 47s      & NA        & NA        \\
Bank Marketing   & 2m\,37s  & 2m\,39s  & 3m\,22s   & 5m\,14s   & 5m\,15s   & 3m\,34s  & 5m\,13s   & 5m\,23s   \\
COMPAS           & 13m\,36s & 14m\,20s & 28m\,16s  & 63m\,32s  & 54m\,52s  & 9m\,16s  & 55m\,27s  & 42m\,51s  \\
Pima Diabetes    & 47s      & 50s      & 1m\,04s   & 1m\,50s   & 1m\,43s   & 1m\,19s  & 1m\,40s   & 2m\,07s   \\
German Credit    & NA       & 49s      & NA        & 1m\,56s   & 1m\,49s   & 1m\,24s  & NA        & 2m\,11s   \\
Insurance        & 1m\,25s  & 1m\,20s  & NA        & 2m\,25s   & 2m\,22s   & 2m\,03s  & 2m\,20s   & 2m\,55s   \\
Life Expectancy  & NA       & 2m\,09s  & 2m\,22s   & 5m\,38s   & 5m\,00s   & 2m\,58s  & NA        & 4m\,42s   \\
UCI Credit Card  & NA       & 7m\,45s  & 9m\,37s   & 30m\,45s  & 26m\,22s  & 11m\,11s & NA        & 21m\,46s  \\
\bottomrule
\end{tabular}
\end{table*}

% \subsection{Discussion}
% \label{sec:eval_discussion}

\paragraph{Applicability}
Out of the 72 dataset--metric combinations (9 datasets $\times$ 8 metrics), 60 produced a valid proof while 12 were marked as not applicable. The metrics with the highest number of NA entries are \emph{balance} and \emph{separability} (4 each), followed by \emph{discrimination} (3) and \emph{uniqueness} (1). These gaps  reflect genuine semantic constraints: balance and separability require a discrete categorical target variable, while the discrimination circuit expects at least one protected-attribute column with binary encoding. Completeness, outliers, relevancy, and sample size are universally applicable and produced proofs for all nine datasets.

\paragraph{Proving Time}
Across the 60 successful runs, the mean proving time is 652.5\,s ($\approx$10.9\,min) with a standard deviation of 902.8\,s ($\approx$15.0\,min). The median is 207.9\,s ($\approx$3.5\,min), indicating that the distribution is right-skewed: the majority of proofs complete within a few minutes, while the largest datasets (COMPAS with 60{,}843 rows and Adult with 48{,}842 rows) and the most computationally intensive metrics (outliers, relevancy, separability, uniqueness) account for the long tail. The fastest proof is completeness on Auto MPG (398 rows, 9 columns) at 9.5\,s; the slowest is outliers on COMPAS (60{,}843 rows, 28 columns) at 3{,}811.8\,s ($\approx$63.5\,min). Proving time correlates strongly with both the number of rows (which determines the number of chunks and merge levels) and the number of columns (which affects the per-chunk circuit complexity for column-wise metrics such as outliers and relevancy).

\paragraph{Proof Size and Verification}
A key property of the recursive \ac{IVC} is that the final proof size is \emph{constant} regardless of the number of rows, columns, or merge levels: every successfully verified proof is exactly 10{,}944 bytes. Verification time is equally stable, consistently measured at 56--60\,ms across all experiments. The aggregation tree thus collapses an arbitrarily large computation trace into a single succinct proof, with verification cost independent of dataset size.

\subsection{Scalability Benchmark}
\label{sec:scalability}

\begin{figure}[t]
    \centering
    \begin{tikzpicture}
\begin{axis}[
    width=\linewidth,
    height=6.2cm,
    xlabel={Dataset Size (number of rows)},
    ylabel={Time (seconds)},
    xmin=0, xmax=210000,
    ymin=0, ymax=950,
    xtick={0,20000,40000,60000,80000,100000,120000,140000,160000,180000,200000},
    xticklabels={0,20k,40k,60k,80k,100k,120k,140k,160k,180k,200k},
    scaled x ticks=false,
    ytick={0,100,200,300,400,500,600,700,800,900},
    yticklabels={0s,100s,200s,300s,400s,500s,600s,700s,800s,900s},
    grid=both,
    grid style={dashed, gray!40},
    minor tick num=1,
    axis background/.style={fill=gray!5},
    enlargelimits=false,
    legend style={
        at={(0.02,0.98)},
        anchor=north west,
        font=\small,
        fill=white,
        draw=gray!30,
    },
    label style={font=\small},
    tick label style={font=\small},
    clip=false,
]

%% --- Total Proving Time ---
\addplot[
    color=blue!70!black,
    thick,
    solid,
    mark=o,
    mark options={fill=white, line width=1.5pt, scale=0.9},
] coordinates {
    (1000,    94.927)
    (10000,  140.491)
    (20000,  183.153)
    (30000,  229.088)
    (40000,  255.458)
    (50000,  320.263)
    (60000,  415.522)
    (70000,  416.108)
    (80000,  429.325)
    (90000,  474.902)
    (100000, 501.619)
    (110000, 607.102)
    (120000, 618.207)
    (130000, 629.691)
    (140000, 633.267)
    (150000, 654.846)
    (160000, 718.592)
    (170000, 800.068)
    (180000, 830.087)
    (190000, 835.975)
    (200000, 868.692)
};
\addlegendentry{Total Proving Time}

%% --- Merge Phase ---
\addplot[
    color=violet,
    semithick,
    solid,
    mark=square,
    mark options={fill=white, line width=1.5pt, scale=0.9},
] coordinates {
    (1000,     2.755)
    (10000,   45.570)
    (20000,   85.807)
    (30000,  125.053)
    (40000,  130.182)
    (50000,  171.590)
    (60000,  170.774)
    (70000,  171.698)
    (80000,  172.227)
    (90000,  207.124)
    (100000, 208.340)
    (110000, 240.265)
    (120000, 240.691)
    (130000, 246.394)
    (140000, 243.667)
    (150000, 246.005)
    (160000, 248.158)
    (170000, 289.653)
    (180000, 294.426)
    (190000, 288.143)
    (200000, 292.315)
};
\addlegendentry{Merge Phase}

%% --- Chunk Phase ---
\addplot[
    color=green!60!black,
    semithick,
    solid,
    mark=triangle,
    mark options={fill=white, line width=1.5pt, scale=1.0},
] coordinates {
    (1000,    92.172)
    (10000,   94.921)
    (20000,   97.346)
    (30000,  104.035)
    (40000,  125.276)
    (50000,  148.673)
    (60000,  244.748)
    (70000,  244.410)
    (80000,  257.098)
    (90000,  267.778)
    (100000, 293.279)
    (110000, 366.837)
    (120000, 377.516)
    (130000, 383.297)
    (140000, 389.600)
    (150000, 408.841)
    (160000, 470.434)
    (170000, 510.415)
    (180000, 535.661)
    (190000, 547.832)
    (200000, 576.377)
};
\addlegendentry{Chunk Phase}

%% --- Labels above Total Proving Time points ---
\node[above, font=\tiny, color=blue!80!black, inner sep=4pt] at (axis cs:1000,    94.927)  {95s};
\node[above, font=\tiny, color=blue!80!black, inner sep=4pt] at (axis cs:10000,  140.491) {140s};
\node[above, font=\tiny, color=blue!80!black, inner sep=4pt] at (axis cs:20000,  183.153) {183s};
\node[above, font=\tiny, color=blue!80!black, inner sep=4pt] at (axis cs:30000,  229.088) {229s};
\node[above, font=\tiny, color=blue!80!black, inner sep=4pt] at (axis cs:40000,  255.458) {255s};
\node[above, font=\tiny, color=blue!80!black, inner sep=4pt] at (axis cs:50000,  320.263) {320s};
\node[above, font=\tiny, color=blue!80!black, inner sep=4pt] at (axis cs:60000,  415.522) {416s};
\node[above, font=\tiny, color=blue!80!black, inner sep=4pt] at (axis cs:70000,  416.108) {416s};
\node[above, font=\tiny, color=blue!80!black, inner sep=4pt] at (axis cs:80000,  429.325) {429s};
\node[above, font=\tiny, color=blue!80!black, inner sep=4pt] at (axis cs:90000,  474.902) {475s};
\node[above, font=\tiny, color=blue!80!black, inner sep=4pt] at (axis cs:100000, 501.619) {502s};
\node[above, font=\tiny, color=blue!80!black, inner sep=4pt] at (axis cs:110000, 607.102) {607s};
\node[above, font=\tiny, color=blue!80!black, inner sep=4pt] at (axis cs:120000, 618.207) {618s};
\node[above, font=\tiny, color=blue!80!black, inner sep=4pt] at (axis cs:130000, 629.691) {630s};
\node[above, font=\tiny, color=blue!80!black, inner sep=4pt] at (axis cs:140000, 633.267) {633s};
\node[above, font=\tiny, color=blue!80!black, inner sep=4pt] at (axis cs:150000, 654.846) {655s};
\node[above, font=\tiny, color=blue!80!black, inner sep=4pt] at (axis cs:160000, 718.592) {719s};
\node[above, font=\tiny, color=blue!80!black, inner sep=4pt] at (axis cs:170000, 800.068) {800s};
\node[above, font=\tiny, color=blue!80!black, inner sep=4pt] at (axis cs:180000, 830.087) {830s};
\node[above, font=\tiny, color=blue!80!black, inner sep=4pt] at (axis cs:190000, 835.975) {836s};
\node[above, font=\tiny, color=blue!80!black, inner sep=4pt] at (axis cs:200000, 868.692) {869s};

\end{axis}
\end{tikzpicture}
    \caption{Proving time as a function of dataset size (1k–200k rows),
             decomposed into chunk phase and merge phase.
             All measurements use the \texttt{sample\_size} circuit
             with $C = 5{,}000$, $M_{\max} = 20$, and
             $W = 10$ parallel workers.}
    \label{fig:scalability}
\end{figure}
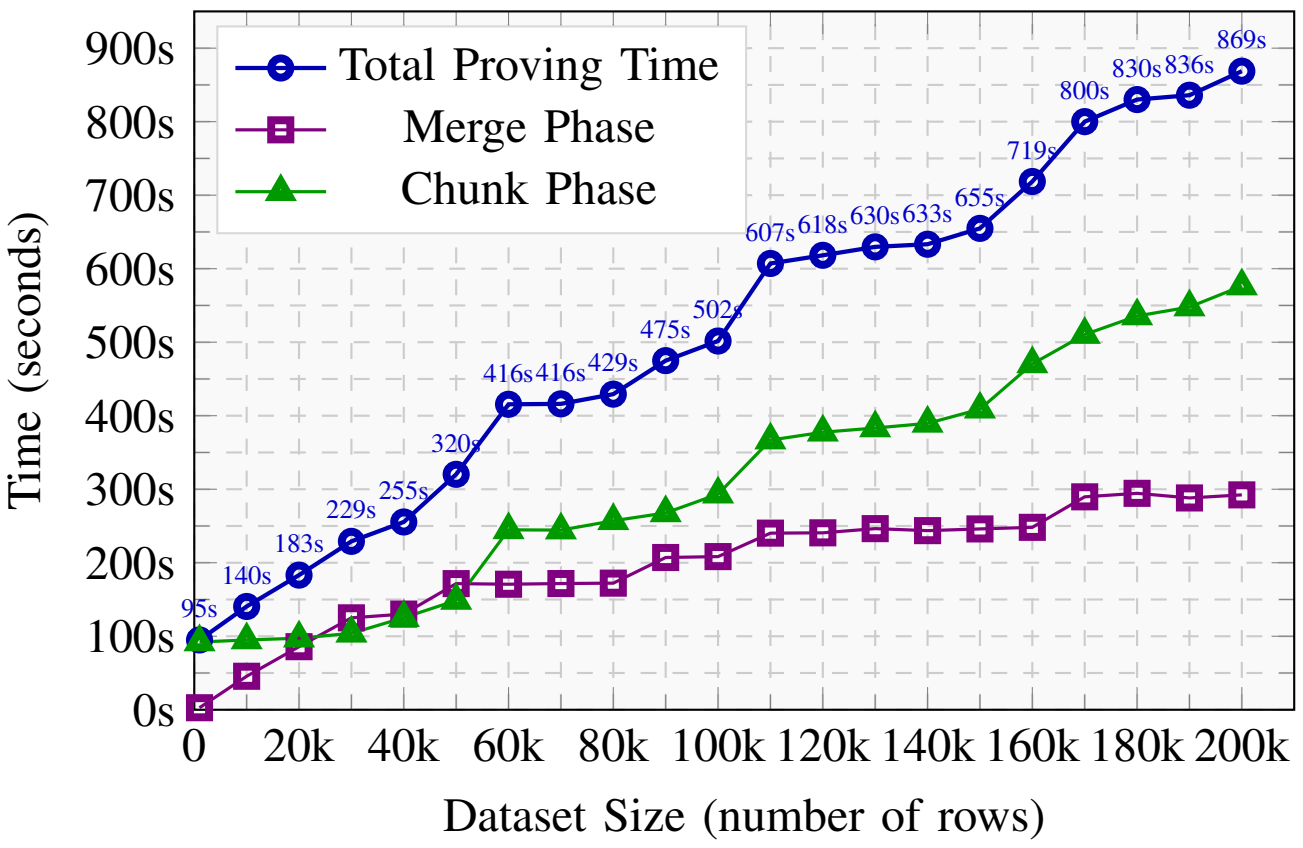

To evaluate how proving time grows with dataset size, we ran the \texttt{sample\_size} circuit on synthetically generated datasets ranging from $1{,}000$ to $200{,}000$ rows, keeping all other parameters fixed. For this experiment we set the chunk size to $C = 5{,}000$ rows
%, larger than the value used in the demonstration study,
so that the $W = 10$ worker processes operate on a sufficient number of independent chunks to remain fully utilised throughout most of the computation, maximising parallel throughput. Figure~\ref{fig:scalability} reports the end-to-end proving time together with the isolated contribution of the chunk and merge phases.

\paragraph{Chunk phase — linear growth}
The chunk phase dominates total proving time and grows approximately linearly with $N$. For a dataset of $N$ rows, the pipeline generates $\lceil N/C \rceil$ independent chunk proofs distributed across $W$ workers, so the number of sequential proving rounds is $\lceil N/(C \cdot W) \rceil$ and the wall-clock cost scales as $\Theta(N/W)$ for fixed $C$ and $W$. Figure~\ref{fig:scalability} confirms this trend: chunk-phase time rises from ${\approx}92$\,s at $1{,}000$ rows to ${\approx}576$\,s at $200{,}000$ rows.

\paragraph{Merge phase — logarithmic growth} The merge phase aggregates the $\lceil N/C \rceil$ chunk proofs into a single root proof via a binary aggregation tree of depth $\lceil \log_2\lceil N/C \rceil \rceil$. Because each level of the tree is processed in parallel across available workers, the number of sequential merge rounds grows only as $O(\log N)$: the benchmarks record 0 merge levels at $1{,}000$ rows (a single chunk requires no aggregation) and just 6 levels at $200{,}000$ rows, with merge-phase time staying below $300$\,s across the entire range.

\paragraph{Overall scaling}
Total proving time is dominated by the linear chunk phase. Over a $200{\times}$ increase in dataset size ($1{,}000 \to 200{,}000$ rows) the total proving time grows from ${\approx}95$\,s to ${\approx}869$\,s, roughly a $9{\times}$ increase, well below the $200{\times}$ growth one would expect from a purely sequential system. This sub-linear behaviour reflects two complementary effects: the $W = 10$ workers absorb a proportional increase in chunk count without a corresponding increase in wall time, while the logarithmic merge overhead remains a small and slowly growing fraction of the total.

\begin{review}
\subsection{Ablation Study}
\label{sec:ablations}

To isolate the effects of parallelism and chunk granularity, we conduct two controlled ablation studies using the \texttt{sample\_size} circuit on a synthetic dataset with $N=50{,}000$ rows and one feature column. Each configuration is executed three times, and Table~\ref{tab:ablations} reports the arithmetic mean and sample standard deviation. The worker-count ablation varies $W \in \{1,2,5,10\}$ while fixing $C=5{,}000$, whereas the chunk-size ablation varies $C \in \{1{,}000,2{,}500,5{,}000\}$ while fixing $W=10$. The single-column configuration was selected to ensure that all worker-count configurations could be executed consistently on the available hardware. Circuit compilation is performed outside the timed proving observations.

\begin{table}[t]
\centering
\begin{review}
\caption{Worker-count and chunk-size ablations on $N=50{,}000$. Values are mean $\pm$ sample standard deviation over three runs.}
\label{tab:ablations}
\scriptsize
\setlength{\tabcolsep}{4pt}
\renewcommand{\arraystretch}{1.10}
\begin{tabular}{lrrr}
\toprule
\textbf{Setting} & \textbf{Total (s)} & \textbf{Chunk (s)} & \textbf{Merge (s)} \\
\midrule
$W=1$  & $473.20\pm4.15$ & $162.62\pm1.63$ & $309.32\pm2.59$ \\
$W=2$  & $300.57\pm0.77$ & $83.66\pm0.39$  & $214.63\pm0.50$ \\
$W=5$  & $191.30\pm0.54$ & $34.40\pm0.04$  & $151.61\pm0.50$ \\
$W=10$ & $186.62\pm0.65$ & $18.91\pm0.15$  & $157.42\pm0.54$ \\
\midrule
$C=1{,}000$ & $391.27\pm2.37$ & $20.70\pm0.27$ & $360.32\pm2.09$ \\
$C=2{,}500$ & $233.74\pm1.09$ & $19.80\pm0.18$ & $203.67\pm1.19$ \\
$C=5{,}000$ & $187.16\pm0.31$ & $19.21\pm0.28$ & $157.64\pm0.04$ \\
\bottomrule
\end{tabular}
\end{review}
\end{table}

\paragraph{Worker count}
Increasing the worker pool substantially reduces proving time, although the improvement exhibits diminishing returns. Moving from one to ten workers reduces the mean proving time from $473.20$\,s to $186.62$\,s, corresponding to a $2.54\times$ speedup. Most of this improvement is already achieved with five workers: increasing $W$ from $5$ to $10$ reduces total proving time by only $2.45\%$. The phase breakdown shows that parallelism primarily benefits independent chunk proving, whose mean execution time decreases from $162.62$\,s with one worker to $18.91$\,s with ten workers. The merge phase does not scale in the same way because recursive aggregation introduces dependencies between tree levels and the number of available merge tasks progressively decreases toward the root.

\paragraph{Chunk size}
Chunk size primarily affects the amount of recursive aggregation required. With $C=1{,}000$, the dataset produces $50$ leaf proofs and $49$ recursive merges across six levels, while $C=5{,}000$ produces $10$ leaf proofs and $9$ merges across four levels. Increasing $C$ from $1{,}000$ to $5{,}000$ therefore reduces the mean proving time from $391.27$\,s to $187.16$\,s, corresponding to a $2.09\times$ improvement. Chunk-phase time remains approximately constant at $19$--$21$\,s because all configurations retain ten active workers, whereas merge time decreases substantially from $360.32$\,s to $157.64$\,s. Among the evaluated configurations, $C=5{,}000$ therefore provides the shortest proving time.

\paragraph{Variability and verification}
The observed variability is small across all configurations, with the standard deviation of total proving time remaining below $4.2$\,s. Proof size remains constant at $10{,}944$ bytes across all runs, while verification time remains between $56$ and $60$\,ms. These results show that worker count and chunk size primarily affect prover-side performance while leaving proof size and verification cost unchanged.
\end{review}

\section{Discussion and Limitations}
\label{sec:discussion}

The experimental results confirm that ZKData is practically viable for high-stakes, infrequent auditing scenarios such as regulatory compliance checks or pre-deployment fairness certifications, where the verification cost (10{,}944 bytes, 56--60\,ms) is far more important than proving time. It is not suited for real-time monitoring: column-wise metrics on large, high-dimensional datasets can require tens of minutes. We therefore regard ZKData as complementary to conventional data profiling tools, invoked once to produce a verifiable certificate rather than as an interactive analysis engine.

\paragraph{Scalability}
The chunk phase scales as $\Theta(N/W)$ for fixed chunk size and worker count, while the recursive merge phase grows with the depth of the aggregation tree.
\begin{review}
The ablation study shows that increasing parallelism substantially reduces chunk-proving time, but with diminishing returns as the merge phase becomes dominant: increasing the worker count from five to ten reduces total proving time by only $2.45\%$. Chunk size also has a significant effect on performance, as larger chunks reduce the number of recursive proofs and merge levels. These results indicate that scalability depends on balancing chunk granularity and available parallelism, and not merely on increasing the worker count alone.
\end{review}

\paragraph{Framework coverage}
The 7 excluded Data Readiness properties all require information exogenous to the dataset at proving time (ground-truth labels, training configuration, temporal provenance), so their omission is a fundamental dependency constraint, not a ZKP limitation. 
\begin{review}
Duplicate detection across chunk boundaries is a partial exception: identifying a duplicate in different chunks, which are proved independently, requires maintaining and verifying information about previously seen records across proofs. We plan to investigate probabilistic set-membership structures, such as Bloom-filter circuits, to address this limitation in future work.
\end{review}

\begin{comment}
\paragraph{Data commitment and integrity}
The recursive aggregation tree implicitly constructs a Merkle-like commitment over the dataset: each chunk proof binds to its slice of the data, and the merge proofs propagate those bindings up to the root. The root proof therefore carries a cryptographic commitment to the entire dataset. Since the computed Merkle root is exposed as a public input, the data provider could publish the hash root alongside the proof, and any party holding the raw data could recompute the root and confirm the binding. This extension requires no architectural change: it adds only a public output wire to the merge circuit, and we regard it as a natural next step toward a fully auditable protocol.
\end{comment}

\begin{review}
\paragraph{Data commitment and integrity}
The recursive aggregation tree constructs a Merkle-like commitment over the complete dataset: each chunk proof binds to its corresponding data slice, while merge proofs combine and propagate these commitments up to the root. For auditing, the resulting dataset commitment is established with the Auditor before the metric query is issued and is subsequently included in the verified public outputs. The Auditor accepts the result only if the commitment recovered from the root proof matches this pre-established value, thereby binding the reported metric values to the dataset identified before the audit query. This commitment does not, however, establish the provenance or factual correctness of the records before they are committed; this remains the responsibility of the data provider or of an external data-governance process. Consequently, ZKData provides dataset-level auditability. Establishing that a particular model was trained on the committed dataset requires an external training-process binding or integration with a proof-of-training mechanism.
\end{review}

\paragraph{Limitations}
Circuit geometry (chunk size $C$, maximum column width $M_{\max}$) is fixed at compile time; any schema change requires recompilation. 
\begin{review}
Fixed-point encoding has a resolution of $1/f$, so values within one quantization step of a metric threshold may be classified differently; for example, with $f=100$, $x=0.499$ may be represented as $0.50$ and cross a discrimination threshold $\theta=0.50$.
\end{review}
Finally, the sentinel value $s = 2^{63}-1$ used to encode missing entries can collide with legitimate 64-bit integer keys; users should verify their data does not contain this value before ingestion.

\section{Conclusions and Future Work}
\label{sec:conclusions}
\begin{review}
We presented ZKData, a system for auditing dataset quality properties using recursive zero-knowledge proofs while protecting private and sensitive semantic information contained in the raw dataset.
\end{review}
By decomposing datasets into fixed-size chunks and aggregating their proofs via a binary IVC tree, ZKData produces a single succinct proof, constant in size and verifiable in under 60\,ms, regardless of dataset cardinality. Experiments on nine real-world fairness datasets and a scalability benchmark up to 200{,}000 rows confirm that the system is practically feasible, with proving times ranging from under 10 seconds for small datasets to roughly 60 minutes for the largest, most complex metric--dataset combinations.

Future work will pursue three directions. First, \emph{distributed proving}: offloading the worker pool across multiple machines would reduce chunk-phase wall time proportionally and remove the memory ceiling that currently caps parallelism. Second, \emph{quad-tree aggregation}: replacing the binary IVC tree with a quad-tree structure would naturally accommodate datasets with varying schema sizes, allowing chunks of differing column widths to be proved with locally compiled circuits and aggregated into a single root proof without requiring a globally fixed $M_{\max}$ at compile time. Third, \emph{expanded metric coverage}: extending the implemented circuits to support cross-chunk duplicate detection via probabilistic sketches and to cover additional Data Readiness for AI properties as the broader ZKP toolchain matures.

\bibliographystyle{IEEEtran}
\bibliography{bibliography}

\end{document}